\documentclass[letterpaper]{article} 
\usepackage{aaai2027}  
\usepackage[hyphens]{url}  
\usepackage{graphicx} 
\usepackage{natbib}  
\usepackage{caption} 
\usepackage{booktabs}
\usepackage{multirow}
\usepackage{amsmath}
\nocopyright
\newcommand{\rowstrut}{\rule[-0.1em]{0pt}{1.05em}}
\usepackage{algorithm}
\usepackage{algorithmic}

\usepackage{newfloat}
\usepackage{listings}
\DeclareCaptionStyle{ruled}{labelfont=normalfont,labelsep=colon,strut=off} 
\floatstyle{ruled}
\newfloat{listing}{tb}{lst}{}
\floatname{listing}{Listing}

\title{CasCE: Modeling Event-Controlled Community Evolution for \\ Information Popularity Prediction}
\author{
    Yukun Zhou\textsuperscript{\rm 1},
    Dajiang Liu\textsuperscript{\rm 1},
    Fei Hao\textsuperscript{\rm 2},
    Tianjin Huang\textsuperscript{\rm 3},
    Jiaxing Shang\textsuperscript{\rm 1}\corresponding
}
\affiliations{
    \textsuperscript{\rm 1}College of Computer Science, Chongqing University, Chongqing, China\\
    \textsuperscript{\rm 2}School of Artificial Intelligence and Computer Science, Shaanxi Normal University, Xi'an, China\\
    \textsuperscript{\rm 3}Department of Computer Science, University of Exeter, Exeter, UK\\
    zhouyk@stu.cqu.edu.cn, \{liudj, shangjx\}@cqu.edu.cn, feehao@gmail.com, t.huang2@exeter.ac.uk
}

\begin{document}

\maketitle

\begin{abstract}
Predicting information popularity from partial diffusion observations is a fundamental problem in information diffusion analysis. In real-world cascades, popularity emerges from the asynchronous growth of multiple user communities formed by shared interests or social ties. As propagation events occur, these communities exhibit heterogeneous activation and evolution patterns that collectively shape future cascade growth. However, existing methods primarily model node-level interactions or treat an entire cascade as a homogeneous diffusion process, overlooking the evolving dynamics of individual communities and their contributions to popularity prediction. To address this limitation, we propose CasCE, an event-controlled community evolution framework for information popularity prediction. CasCE explicitly models the temporal evolution of community states under the guidance of propagation events, where observed community growth over consecutive time intervals provides direct supervision for intermediate community representations. It further captures future cascade evolution by learning cascade-conditioned stable latent dynamics, enabling robust extrapolation beyond the observed diffusion. The forecasted dynamics are integrated with the observed cascade representation to estimate future popularity increments. Extensive experiments on Twitter, Weibo, and APS demonstrate that CasCE consistently outperforms state-of-the-art methods across all six evaluation settings, reducing MSLE and MAPE by up to 13.4\% and 10.0\%, respectively.
\end{abstract}

\begin{links}
    \link{Code}{https://github.com/yukun-z/CasCE}
\end{links}

\section{Introduction}

Online social platforms allow users to create, repost, and cite content, producing information cascades that record how information spreads over time \cite{cheng2014cascades}. Information popularity prediction aims to estimate the future growth of a cascade from its observed diffusion. Accurate prediction benefits applications such as viral marketing \cite{rizoiu2017online}, emerging-event detection \cite{steuber2023realtime}, and content recommendation \cite{wang2018learning}. However, complex network interactions, irregular propagation events, and heterogeneous user engagement make future cascade growth highly dynamic and difficult to predict.

\begin{figure}[t]
\centering
\includegraphics[width=\columnwidth]{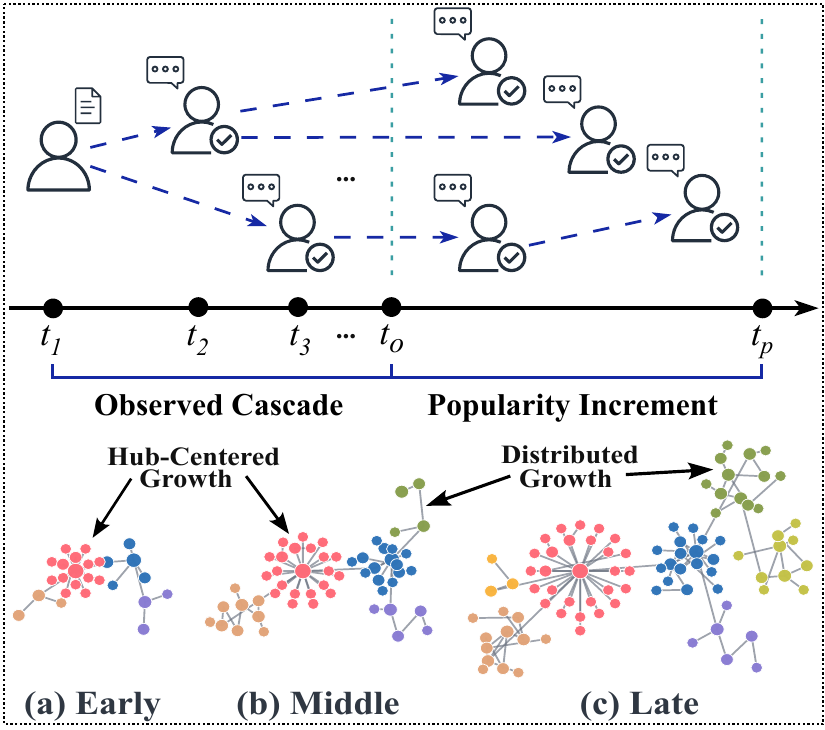}
\caption{Illustration of information popularity prediction and community-level diffusion dynamics in a cascade.}
\label{fig:example}
\end{figure}

Existing approaches have progressed from manually designed features and predefined diffusion processes to deep models that learn structural and temporal patterns directly from cascade sequences or graphs \cite{li2017deepcas}. Most deep models encode individual nodes or propagation events and aggregate them into unified cascade representations. More recently, methods based on neural ordinary differential equations (ODEs) \cite{chen2018neural} have begun to model cascade dynamics from a continuous-time perspective. CasFT models growth-rate dynamics during the observation period and extends them into the prediction period to provide dynamic cues for future trend generation \cite{jing2025casft}, while VNOIP employs variational neural ODEs to model the continuous-time dynamics of overall popularity trajectories \cite{wang2026vnoip}. Nevertheless, these methods primarily characterize diffusion at the level of individual events or the overall cascade, leaving the evolving mesoscopic organization between them insufficiently explored.

A community perspective provides a natural way to examine this mesoscopic layer. As illustrated in Fig.~\ref{fig:example}, the upper part presents the information popularity prediction task, while the lower part shows community-level diffusion dynamics in a real-world cascade across three diffusion stages, with node colors indicating community membership. As propagation events arrive, communities exhibit distinct activation and growth trajectories, revealing how diffusion activity is distributed across communities and accumulated within them. These trajectories collectively drive the evolution of overall cascade popularity, and their stage-wise variations may contain cues about subsequent cascade growth. Modeling their continuous evolution may therefore preserve dynamic information obscured by overall aggregation. However, extending this modeling paradigm to the community level raises two challenges. First, irregularly arriving propagation events affect communities differently, making their distinct trajectories difficult to capture. Second, heterogeneous dynamics across cascades make it difficult to translate observed community evolution into reliable predictions of future cascade-level popularity growth.

To address these challenges, we propose CasCE, an event-controlled and growth-supervised community evolution framework for information popularity prediction. CasCE derives community-specific controls from irregular propagation events to drive the continuous evolution of community states and aligns these states with observed community growth through supervision over consecutive time intervals. The evolved community states are hierarchically aggregated into a cascade-state sequence, whose future dynamics are extrapolated through cascade-conditioned stable latent evolution. The forecasted dynamics are then integrated with the observed cascade representation to predict future popularity growth. Our main contributions are summarized below.

\begin{itemize}
    \item We introduce a community-centered perspective for information popularity prediction, characterizing heterogeneous diffusion dynamics at the mesoscopic level between individual propagation events and the overall cascade.

    \item We develop an event-controlled and growth-supervised community evolution framework that captures distinct community trajectories under irregular propagation events. Hierarchical aggregation and cascade-conditioned stable latent evolution translate observed community dynamics into reliable predictions of future cascade growth.

    \item Extensive experiments on three real-world datasets demonstrate that CasCE outperforms state-of-the-art baselines across six prediction settings, achieving improvements of up to 13.4\% in MSLE and 10.0\% in MAPE.
\end{itemize}

\section{Related Work}

\noindent\textbf{Feature engineering-based methods.}
Early studies predict information popularity using manually designed content, user, temporal, and structural features. Ma et al. combine textual content with social context for hashtag popularity prediction \cite{ma2013predicting}. Cheng et al. examine early temporal and structural signals of cascade growth \cite{cheng2014cascades}, while Wu et al. characterize popularity evolution through multi-scale temporal decomposition \cite{wu2016unfolding}. Although interpretable, these methods rely on task-specific features and platform-dependent statistics, limiting their generalizability.

\noindent\textbf{Process-based methods.}
Process-based approaches describe popularity evolution through explicit diffusion mechanisms. SpikeM models rise-and-fall patterns using an epidemic-inspired process \cite{matsubara2012rise}. Reinforced Poisson processes capture the rich-get-richer effect \cite{shen2014modeling}, whereas SEISMIC estimates future diffusion through a self-exciting point process \cite{zhao2015seismic}. Despite their interpretability, predefined mechanisms may lack the flexibility to capture complex structures and heterogeneous dynamics.

\noindent\textbf{Deep learning-based methods.}
Deep learning methods automatically learn cascade representations from diffusion data. DeepCas encodes random-walk paths sampled from cascade graphs \cite{li2017deepcas}, while DeepHawkes incorporates Hawkes-process factors into recurrent networks \cite{cao2017deephawkes}. Subsequent methods capture structural and temporal dependencies through evolving graphs \cite{chen2019information}, while VaCas and CasFlow employ variational inference \cite{zhou2020variational} and normalizing flows \cite{xu2021casflow}, respectively. Recent approaches further model cascade evolution in continuous time. CTCP updates user and cascade representations upon event arrivals \cite{lu2023continuous}, and CasDO combines neural ODEs with probabilistic diffusion modeling \cite{cheng2024probabilistic}. CasFT uses continuous dynamic cues to guide future trend generation \cite{jing2025casft}, while VNOIP models continuous popularity trajectories and their uncertainty through variational neural ODEs \cite{wang2026vnoip}. Nevertheless, existing predictors primarily organize diffusion around individual users, events, graph snapshots, or cascade-level trajectories. Although community structure shapes information virality \cite{weng2013virality}, communities are rarely modeled as distinct evolving units for popularity prediction. Event-driven community evolution and its translation into reliable future cascade predictions therefore remain insufficiently explored.

\section{Problem Definition}

\noindent\textbf{Cascade Graph:}
Given the diffusion records of an information item up to time $t_o$, its cascade graph is denoted by $\mathcal{G}^{c}(t_o)=(\mathcal{V}^{c},\mathcal{E}^{c})$, where $\mathcal{V}^{c}$ and $\mathcal{E}^{c}$ denote the participating users and their propagation relationships.

\noindent\textbf{Global Graph:}
The global graph $\mathcal{G}^{g}=(\mathcal{V}^{g},\mathcal{E}^{g})$ represents the user interaction network, where $\mathcal{V}^{g}$ and $\mathcal{E}^{g}$ denote the users and their observed relationships up to time $t_o$.

\noindent\textbf{Cascade Event Sequence:}
Each propagation edge $e_n=(u_{i_n},u_{j_n},t_n)$ indicates that user $u_{j_n}$ receives or reposts the information from user $u_{i_n}$ at time $t_n$. Arranging these events chronologically yields the cascade event sequence $\mathcal{S}(t_o)=\{e_n\}_{n=1}^{N}$, where $N$ is the number of observed propagation events and $t_1\leq t_2\leq\cdots\leq t_N\leq t_o$.

\noindent\textbf{Cascade Popularity Prediction:}
Given $\mathcal{G}^{g}$, $\mathcal{G}^{c}(t_o)$, and $\mathcal{S}(t_o)$, we predict the cascade's incremental popularity $\Delta P=P(t_p)-P(t_o)$ from observation time $t_o$ to prediction time $t_p>t_o$, where $P(t)$ is the number of users in the cascade by time $t$.

\section{Methodology}
\begin{figure*}[t]
    \centering
    \includegraphics[width=\textwidth]{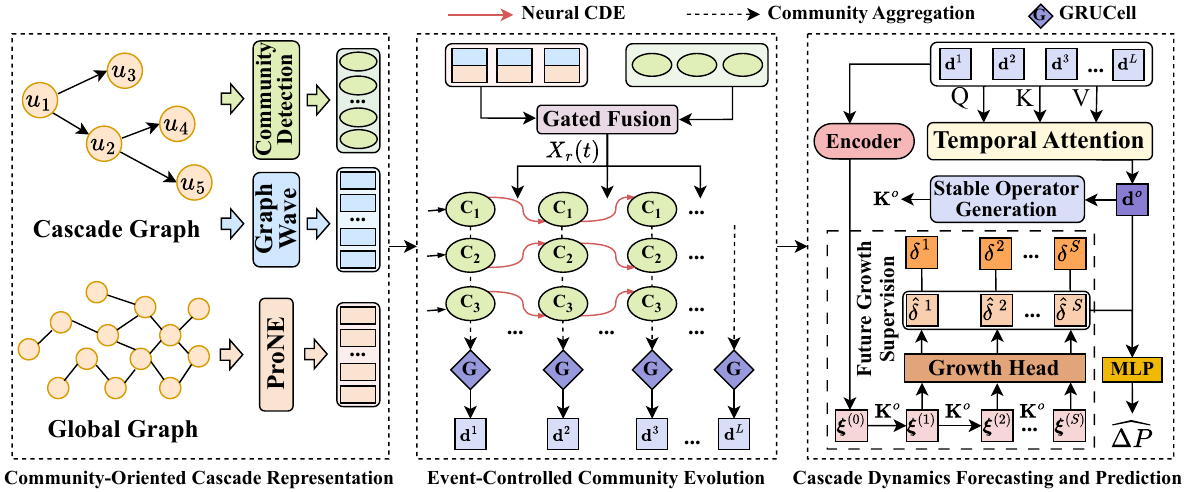}
    \caption{Overview of the CasCE framework.}
    \label{fig:framework}
\end{figure*}

Figure~\ref{fig:framework} illustrates CasCE. It first constructs a community-oriented cascade representation from local and global structures. Propagation events then control the continuous evolution of community states, whose intermediate states are aligned with observed growth. The evolved states are hierarchically aggregated and extrapolated into the prediction window to predict incremental popularity.

\subsection{Community-Oriented Cascade Representation}

We first identify communities in the observed cascade and encode node roles from local and global structural views. This representation provides both the organizational units and structural evidence required for subsequent community-wise event modeling.

\noindent\textbf{Community Construction.}
We convert $\mathcal{G}^{c}(t_o)$ into an undirected graph and apply Louvain \cite{blondel2008fast}, obtaining a fixed community partition $\mathcal{C}=\{\mathcal{C}_{r}\}_{r=1}^{R}$, where $R$ is the number of detected communities and each observed node belongs to one community. Community detection covers all observed nodes, whereas node- and event-level computation is limited to an early subset. Activity outside this subset is retained through community-level statistics, allowing the subsequent evolution module to preserve information from the complete observation window without encoding every node individually. 

\noindent\textbf{Structural Encoding.}
 For each modeled node $u_k$, GraphWave \cite{donnat2018learning} extracts a local role representation $\mathbf{x}_k^{c}$ from the bounded cascade graph, while sparse matrix factorization \cite{zhang2019prone} yields a global representation $\mathbf{x}_k^{g}$ from the global graph $\mathcal{G}^{g}$ constructed by aggregating the observation-window cascade graphs. The local view describes the node's propagation role within the cascade, whereas the global view reflects its broader structural position. Since their usefulness may vary across nodes, we independently gate the two views and combine them:
\begin{equation}
\begin{aligned}
\widetilde{\mathbf{x}}_k^{v}
&=\sigma\!\left(\mathbf{W}_{v}\mathrm{LN}(\mathbf{x}_k^{v})+\mathbf{b}_{v}\right)
\odot\mathrm{LN}(\mathbf{x}_k^{v}),\quad v\in\{c,g\},\\
\mathbf{x}_k
&=\mathrm{LN}\!\left(\widetilde{\mathbf{x}}_k^{c}\,\Vert\,
\widetilde{\mathbf{x}}_k^{g}\right),
\end{aligned}
\end{equation}
where $\mathrm{LN}$, $\sigma$, $\odot$, and $\Vert$ denote layer normalization, sigmoid activation, element-wise multiplication, and concatenation, respectively.
The resulting $\mathbf{x}_k$ is used when encoding diffusion events associated with $u_k$.

\subsection{Event-Controlled Community Evolution}
\label{sec:community_evolution}

Given the fixed community partition, CasCE models how the diffusion state of each community evolves as propagation events arrive. It partitions $[0,t_o]$ into $L$ intervals and each interval into early, middle, and late stages, allowing irregular events to influence each community's state evolution within an interval. Let $\tau_{\ell,m}$ be the boundary after stage $m$ of interval $\ell$, with $\mathbf{h}_r^{\ell,m}=\mathbf{h}_r(\tau_{\ell,m})$ and $m\in\{0,1,2,3\}$. An individual track is maintained for each community represented in the bounded node and event inputs, while communities appearing only outside these inputs share an aggregate track. Each track starts from zero in its first active interval and subsequently evolves across stages and intervals.

\noindent\textbf{Stage-wise Event Control.}
Each modeled event $e_n=(u_{i_n},u_{j_n},t_n)$ is encoded from its endpoint representations and structural-temporal context $\boldsymbol{\phi}_{e_n}$. The latter compactly describes information such as the structural difference between the endpoints, propagation timing, and diffusion depth:
\begin{equation}
\mathbf{q}_{e_n}
=f_e\!\left(\mathbf{x}_{i_n},\mathbf{x}_{j_n},
\boldsymbol{\phi}_{e_n}\right).
\end{equation}
The event is assigned to the community of its child node $u_{j_n}$. Attention pooling then summarizes the events $\mathcal{B}_r^{\ell,m}$ assigned to track $r$ in the current stage:
\begin{equation}
\overline{\mathbf{q}}_r^{\ell,m}
=\mathrm{Attn}\!\left(
\{\mathbf{q}_{e_n}\mid e_n\in\mathcal{B}_r^{\ell,m}\}\right).
\end{equation}
The summary is zero when no event occurs, so event evidence enters the evolution only when the corresponding track receives modeled propagation activity.

Observable community statistics, including historical activity and cross-community interactions, are encoded as interval context $\mathbf{c}_r^\ell$. The preceding state and this context determine how much of the stage-wise event summary should be incorporated:
\begin{equation}
\begin{aligned}
\boldsymbol{\beta}_r^{\ell,m}
&=\sigma\!\left(f_{\beta}\!\left(
\mathbf{h}_r^{\ell,m-1}\Vert\mathbf{c}_r^\ell\right)\right),\\
\mathbf{a}_r^{\ell,m}
&=\mathbf{c}_r^\ell+
\boldsymbol{\beta}_r^{\ell,m}\odot\overline{\mathbf{q}}_r^{\ell,m},
\end{aligned}
\end{equation}
where $\mathbf{a}_r^{\ell,m}$ is the control evidence for the current stage. The residual form retains the observable community context while using $\boldsymbol{\beta}_r^{\ell,m}$ to adapt the contribution of newly arriving events.

Activity outside the bounded inputs is still assigned according to the complete community partition. It contributes either to the statistics of an individually modeled community or to the aggregate track. The aggregate track receives no event summary and instead evolves from observable historical activity, cross-community interactions, and temporal information.

The control generator combines the preceding state, control evidence, and temporal encoding $\mathbf{t}_{\ell,m}$ to produce
\begin{equation}
\Delta\mathbf{X}_r^{\ell,m}
=f_c\!\left(\mathbf{h}_r^{\ell,m-1},
\mathbf{a}_r^{\ell,m},\mathbf{t}_{\ell,m}\right)
\Delta\tau_{\ell,m}.
\end{equation}
These increments define a piecewise-linear path $\mathbf{X}_r(t)$ that drives a neural controlled differential equation \cite{kidger2020neural}:
\begin{equation}
\frac{d\mathbf{h}_r(t)}{dt}
=F_\theta(\mathbf{h}_r(t))\frac{d\mathbf{X}_r(t)}{dt},
\end{equation}
where $\Delta\tau_{\ell,m}=\tau_{\ell,m}-\tau_{\ell,m-1}$. The increments form a piecewise-linear control path over the three stages. The vector field $F_\theta$ is shared across tracks, but each community follows an individual trajectory determined by its control path. A state can therefore continue evolving without new events through its accumulated context and temporal information.

\noindent\textbf{Community Growth Supervision.}
Current-interval growth and its direct derivatives are excluded from the track control context and serve as growth targets. The interval-end state $\mathbf{h}_r^\ell=\mathbf{h}_r^{\ell,3}$ is decoded by a head shared across tracks:
\begin{equation}
\widehat{g}_r^\ell
=\mathrm{Softplus}\!\left(f_g(\mathbf{h}_r^\ell)\right).
\end{equation}
During training, each individual track reconstructs its community growth $g_r^\ell$, while the aggregate track reconstructs the combined growth of the communities it represents. This is same-interval reconstruction rather than next-interval forecasting. It directly aligns the intermediate continuous state with observable community growth while avoiding leakage of the target into the control context.

\subsection{Hierarchical Cascade Dynamics Encoding}

We next aggregate the distributed track states into cascade states at consecutive time intervals and encode their temporal evolution. This produces a cascade-state sequence together with an observation-window representation for future dynamics forecasting.

\noindent\textbf{Community-to-cascade aggregation.}
At the end of interval $\ell$, the states $\{\mathbf{h}_r^\ell\}_r$ describe the diffusion status of different communities. Since their contributions to overall cascade evolution may differ, multi-head attention pools the active track states into
\begin{equation}
\mathbf{z}^{\ell}
=\operatorname{MHAttnPool}\!\left(
\{\mathbf{h}_r^{\ell}\mid r\in\mathcal{R}_\ell\}\right),
\end{equation}
where $\mathcal{R}_\ell$ contains the active tracks, including the aggregate track after activation. Thus, $\mathbf{z}^{\ell}$ adaptively summarizes the community composition and diffusion status of the cascade at the current interval.

\noindent\textbf{Temporal cascade encoding.}
The chronological cascade states are processed by a GRU to capture dependencies and cumulative effects across observation intervals:
\begin{equation}
\{\mathbf{d}_{\mathrm{cas}}^{\ell}\}_{\ell=1}^{L}
=\operatorname{GRU}_{\mathrm{cas}}([\mathbf{z}^{1},\ldots,\mathbf{z}^{L}]).
\end{equation}
A shared decoder reconstructs the overall cascade growth in each interval, while temporal attention weights the encoded states to form the observation-window representation:
\begin{equation}
\begin{aligned}
\widehat{g}^{\,\ell}
&=\mathrm{Softplus}\!\left(
\operatorname{Dec}_{\mathrm{int}}(\mathbf{d}_{\mathrm{cas}}^{\ell})\right),\\
\mathbf{d}_{\mathrm{cas}}^{o}
&=\operatorname{TAttn}\!\left(
\{\mathbf{d}_{\mathrm{cas}}^{\ell}\}_{\ell=1}^{L}\right).
\end{aligned}
\end{equation}
The interval reconstruction further constrains the encoded cascade states. Unlike directly pooling all observed events into a static vector, the hierarchy preserves how the cascade-level state changes as its constituent communities become active and evolve.

\subsection{Cross-Window Dynamics Forecasting}

The preceding module characterizes evolution within the observation window, but direct regression from its final representation would compress the entire post-observation process into a single output. Moreover, cascades with similar observed popularity can exhibit different subsequent growth trajectories. CasCE therefore uses a cascade-conditioned multi-operator Koopman forecaster to extrapolate the observed state sequence beyond $t_o$.

\noindent\textbf{Context-conditioned stable dynamics.}
Following Koopman representations \cite{lusch2018deep}, the observed nonlinear cascade dynamics are mapped into a latent space where future evolution can be approximated by linear transitions. The last encoded observation state initializes future rollout:
\begin{equation}
\boldsymbol{\xi}^{(0)}
=\operatorname{Last}\!\left(
\operatorname{Enc}_{\mathrm{K}}(
[\mathbf{d}_{\mathrm{cas}}^{1},\ldots,\mathbf{d}_{\mathrm{cas}}^{L}])
\right).
\end{equation}
Rather than applying a single transition to all cascades, the observation-window representation selects a mixture of $J$ learnable stable generators:
\begin{equation}
\begin{aligned}
\boldsymbol{\alpha}
&=\operatorname{softmax}\!\left(
\operatorname{MLP}_{\alpha}(\mathbf{d}_{\mathrm{cas}}^{o})\right),\\
\mathbf{A}_{j}
&=\mathbf{R}_{j}-\mathbf{R}_{j}^{\top}
-\operatorname{Diag}(\mathrm{Softplus}(\mathbf{s}_{j})+\epsilon),\\
\mathbf{A}^{o}
&=\sum_{j=1}^{J}\alpha_j\mathbf{A}_{j},
\end{aligned}
\end{equation}
where $\mathbf{R}_{j}$ and $\mathbf{s}_{j}$ are learnable and $\epsilon>0$. The skew-symmetric component and negative diagonal decay constrain the generated dynamics. Their weighted combination $\mathbf{A}^{o}$ is cascade specific and converted into a stable discrete transition through repeated Cayley steps:
\begin{equation}
\begin{aligned}
Q&=\max\!\left(1,\left\lceil\Delta_p/\Delta_o\right\rceil\right),
\qquad \Delta=\Delta_p/Q,\\
\widetilde{\mathbf{K}}^{o}
&=\left(\mathbf{I}-\tfrac{\Delta}{2}\mathbf{A}^{o}\right)^{-1}
\left(\mathbf{I}+\tfrac{\Delta}{2}\mathbf{A}^{o}\right),\\
\mathbf{K}^{o}&=(\widetilde{\mathbf{K}}^{o})^{Q},
\end{aligned}
\end{equation}
where $\Delta_p$ and $\Delta_o$ are the future-stage and observation-step durations. Dividing a long forecast step into $Q$ substeps keeps its discretization comparable to the observation dynamics before composing the final transition $\mathbf{K}^{o}$.

\noindent\textbf{Future-stage rollout.}
For $t_o=\vartheta_0<\cdots<\vartheta_S=t_p$, the latent state is recursively propagated and decoded into non-negative stage growth:
\begin{equation}
\begin{aligned}
\boldsymbol{\xi}^{(s)}
&=\mathbf{K}^{o}\boldsymbol{\xi}^{(s-1)},\\
\widehat{\delta}^{\,s}
&=\mathrm{Softplus}\!\left(
\operatorname{MLP}_{\mathrm{fut}}(\boldsymbol{\xi}^{(s)})\right),
\quad s=1,\ldots,S.
\end{aligned}
\end{equation}
These estimates form the future growth trajectory
$\widehat{\boldsymbol{\delta}}^{p}
=[\widehat{\delta}^{\,1},\ldots,\widehat{\delta}^{\,S}]$. Its temporal pattern provides a dynamic cue beyond the single observation-window representation. The detached log-transformed trajectory is encoded as
\begin{equation}
\mathbf{d}_{\mathrm{fut}}^{p}
=\operatorname{Enc}_{\mathrm{fut}}\!\left(
\log\!\left(\mathbf{1}+\operatorname{sg}(
\widehat{\boldsymbol{\delta}}^{p})\right)\right),
\end{equation}
where $\operatorname{sg}$ denotes stop-gradient. During training, the trajectory receives stage-wise supervision and can also receive cumulative supervision. The future targets are used only to construct these auxiliary objectives and are not model inputs.

\subsection{Popularity Prediction and Joint Optimization}

\noindent\textbf{Popularity prediction.} Observed growth and cascade-scale statistics $\mathbf{s}^{o}$ summarize the scale and temporal distribution of activity within the observation window. They are encoded as $\mathbf{e}_{\mathrm{scale}}^{o}=\operatorname{Enc}_{\mathrm{scale}}(\mathbf{s}^{o})$ and combined with $\mathbf{d}_{\mathrm{cas}}^{o}$. The future representation is incorporated through gated residual fusion:

\begin{equation}
\begin{aligned}
\mathbf{b}^{o}
&=\mathbf{d}_{\mathrm{cas}}^{o}\Vert\mathbf{e}_{\mathrm{scale}}^{o},\\
\boldsymbol{\gamma}^{p}
&=\sigma\!\left(\operatorname{MLP}_{\mathrm{gate}}(
\mathbf{b}^{o}\Vert\mathbf{d}_{\mathrm{fut}}^{p})\right),\\
\mathbf{f}^{p}
&=\mathbf{b}^{o}+\boldsymbol{\gamma}^{p}\odot
\mathbf{W}_{\mathrm{f}}\mathbf{d}_{\mathrm{fut}}^{p}.
\end{aligned}
\end{equation}
The fused representation is further combined with the observed statistics and a detached summary of the future-stage estimates:
\begin{equation}
\begin{aligned}
\mathbf{q}^{p}
&=\operatorname{Sum}_{\mathrm{fut}}\!\left(
\operatorname{sg}(\widehat{\boldsymbol{\delta}}^{p})\right),&
\mathbf{v}^{p}
&=\mathrm{LN}\!\left(
\mathbf{f}^{p}\Vert\mathbf{s}^{o}\Vert\mathbf{q}^{p}\right).
\end{aligned}
\end{equation}
A base estimate is first produced from $\mathbf{v}^{p}$ and then refined through residual correction in log-count space:
\begin{equation}
\begin{aligned}
\widetilde{\Delta P}
&=\operatorname{Pred}(\mathbf{v}^{p}),\\
\widehat{\Delta P}
&=\operatorname{Corr}_{\log}\!\left(
\widetilde{\Delta P},\mathbf{v}^{p},\mathbf{s}^{o},
\widehat{\boldsymbol{\delta}}^{p}\right).
\end{aligned}
\end{equation}
The base branch uses detached future cues so that an auxiliary rollout cannot directly dominate the main representation. In contrast, the correction consumes the undetached future summary internally and preserves a gradient path from the final prediction objective to the future dynamics module.

\noindent\textbf{Joint optimization.}
Let $\rho_{\log}(a,b)=[\log_2(a+1)-\log_2(b+1)]^2$. The primary prediction objective is
\begin{equation}
\mathcal{L}_{\mathrm{pop}}
=\rho_{\log}(\Delta P,\widehat{\Delta P}).
\end{equation}
The observation-side objective supervises interval growth, track growth, and their consistency:
\begin{equation}
\begin{aligned}
\mathcal{L}_{\mathrm{obs}}
={}&\frac{1}{L}\sum_{\ell=1}^{L}
\rho_{\log}(g^\ell,\widehat{g}^{\,\ell})\\
&+\frac{\eta_{\mathrm{com}}}{Z}
\sum_{(r,\ell)\in\Omega^{o}}\omega_{r,\ell}
\rho_{\log}(g_r^\ell,\widehat{g}_r^\ell)\\
&+\frac{\eta_{\mathrm{com}}\eta_{\mathrm{cons}}}{L}
\sum_{\ell=1}^{L}\rho_{\log}\!\left(
g^\ell,\sum_{r\in\mathcal{R}_{\ell}}\widehat{g}_r^\ell\right),
\end{aligned}
\end{equation}
where, $g^\ell$ is the observed cascade growth in interval $\ell$, $\Omega^{o}$ indexes supervised track--interval pairs, $\mathcal{R}_{\ell}$ contains the active tracks, and $Z=\sum_{(r,\ell)\in\Omega^{o}}\omega_{r,\ell}$. The weights balance individual and aggregate tracks and emphasize positive aggregate-track growth.

For $\delta^{s}=P(\vartheta_s)-P(\vartheta_{s-1})$, $G^{s}=\sum_{k=1}^{s}\delta^k$, and $\widehat{G}^{s}=\sum_{k=1}^{s}\widehat{\delta}^{\,k}$, the future objective is
\begin{equation}
\mathcal{L}_{\mathrm{fut}}
=\frac{1}{S}\sum_{s=1}^{S}\!\left[
\rho_{\log}(\delta^{s},\widehat{\delta}^{\,s})
+\eta_{\mathrm{cum}}\rho_{\log}(G^{s},\widehat{G}^{s})
\right].
\end{equation}
As in CasFT \cite{jing2025casft} and VNOIP \cite{wang2026vnoip}, these future targets are used only during training and are unavailable at inference. At the final stage, $G^S=\Delta P$, but $\widehat{G}^S$ remains an auxiliary estimate and $\widehat{\Delta P}$ is the final prediction. The complete training objective is $\mathcal{L}=\mathcal{L}_{\mathrm{pop}}+\lambda_{\mathrm{obs}}\mathcal{L}_{\mathrm{obs}}+\lambda_{\mathrm{fut}}\mathcal{L}_{\mathrm{fut}}$, where the $\lambda$ and $\eta$ coefficients weight the corresponding loss terms.

\section{Experiments}

\begin{table}[t]
\centering
\setlength{\tabcolsep}{3pt}
\begin{tabular*}{\columnwidth}{@{\extracolsep{\fill}}cccc@{}}
\hline
\textbf{Dataset} & \textbf{Twitter} & \textbf{Weibo} & \textbf{APS} \\
\hline
Cascades                   & 86,764    & 119,313    & 207,685   \\
Nodes in $\mathcal{G}^{g}$ & 490,474   & 6,738,040  & 616,316   \\
Edges in $\mathcal{G}^{g}$ & 1,903,230 & 15,249,636 & 3,304,400 \\
Avg.\ popularity           & 94        & 240        & 51        \\
\hline
\multicolumn{4}{c}{\textit{Number of cascades in two observation settings}} \\
Train (1d/0.5h/3y) & 7,308  & 21,463 & 18,511 \\
Val (1d/0.5h/3y)   & 1,566  & 4,599  & 3,967  \\
Test (1d/0.5h/3y)  & 1,566  & 4,599  & 3,966  \\
Train (2d/1h/5y)   & 10,983 & 29,908 & 32,102 \\
Val (2d/1h/5y)     & 2,353  & 6,409  & 6,879  \\
Test (2d/1h/5y)    & 2,353  & 6,408  & 6,879  \\
\hline
\end{tabular*}
\caption{Statistics of the three datasets.}
\label{tab:dataset_statistics}
\end{table}

\begin{table*}[t]
\centering
\resizebox{\textwidth}{!}{
\renewcommand{\arraystretch}{1}
\begin{tabular}{c|cc|cc|cc|cc|cc|cc}
\hline
\multirow{3}{*}{\textbf{Method}}\rowstrut
& \multicolumn{4}{c|}{\textbf{Twitter}}
& \multicolumn{4}{c|}{\textbf{Weibo}}
& \multicolumn{4}{c}{\textbf{APS}} \\
\cline{2-5}\cline{6-9}\cline{10-13}

\rowstrut
& \multicolumn{2}{c|}{\textbf{1 day}} & \multicolumn{2}{c|}{\textbf{2 days}}
& \multicolumn{2}{c|}{\textbf{0.5 hour}} & \multicolumn{2}{c|}{\textbf{1 hour}}
& \multicolumn{2}{c|}{\textbf{3 years}} & \multicolumn{2}{c}{\textbf{5 years}} \\
\cline{2-13}

\rowstrut
& MSLE & \multicolumn{1}{c|}{MAPE}
& MSLE & \multicolumn{1}{c|}{MAPE}
& MSLE & \multicolumn{1}{c|}{MAPE}
& MSLE & \multicolumn{1}{c|}{MAPE}
& MSLE & \multicolumn{1}{c|}{MAPE}
& MSLE & MAPE \\
\hline

DeepCas\rowstrut
& 7.2804 & 0.5973 & 6.6781 & 0.6543
& 4.2267 & 0.4891 & 3.6662 & 0.4720
& 1.9448 & 0.2991 & 1.9114 & 0.3487 \\

DeepHawkes\rowstrut
& 5.8117 & 0.4855 & 3.9739 & 0.4434
& 2.9421 & 0.3456 & 2.6686 & 0.3388
& 2.1394 & 0.2826 & 1.4533 & 0.2932 \\

CasCN\rowstrut
& 5.7709 & 0.4832 & 4.8209 & 0.4858
& 4.4330 & 0.4858 & 3.9303 & 0.4897
& 1.5858 & 0.2635 & 1.4299 & 0.2901 \\

CasFlow\rowstrut
& 5.5265 & 0.4599 & 4.6748 & 0.4442
& 2.4607 & 0.2908 & 2.2611 & 0.3146
& 1.4403 & 0.2341 & 1.4597 & 0.2613 \\

CTCP\rowstrut
& 4.8413 & 0.4016 & 4.4498 & 0.3681
& 2.6914 & 0.2763 & 2.4321 & 0.2676
& 1.6505 & 0.2807 & 1.5467 & 0.2814 \\

CasDO\rowstrut
& 4.6867 & 0.4169 & 3.6012 & 0.4233
& 2.2097 & 0.2541 & \underline{2.0855} & \underline{0.2636}
& \underline{1.2516} & 0.2310 & 1.1857 & 0.2542 \\

CasFT\rowstrut
& \underline{4.1874} & \underline{0.3889} & 3.7676 & 0.4059
& 2.1929 & 0.2520 & 2.1148 & 0.2791
& 1.2654 & \underline{0.2263} & 1.1896 & 0.2609 \\

VNOIP\rowstrut
& 4.3013 & 0.4121 & \underline{3.2724} & \underline{0.3622}
& \underline{2.1566} & \underline{0.2460} & 2.1133 & 0.2670
& 1.2726 & 0.2265 & \underline{1.1835} & \underline{0.2535} \\
\hline

w/o CM\rowstrut
& 4.6012 & 0.3967 & 3.2778 & 0.4011
& 1.9390 & 0.2382 & 1.8738 & 0.2565
& 1.2627 & 0.2245 & 1.1855 & 0.2571 \\

w/o CE\rowstrut
& 4.4840 & 0.3859 & 3.0977 & 0.3538
& 2.0143 & 0.2464 & 1.9280 & 0.2483
& 1.2512 & 0.2250 & 1.1861 & 0.2575 \\

w/o HCA\rowstrut
& 4.4454 & 0.4093 & 3.2110 & 0.3555
& 1.9865 & 0.2432 & 1.9124 & 0.2478
& 1.2879 & 0.2299 & 1.1541 & 0.2560 \\

w/o CDF\rowstrut
& 4.2526 & 0.3860 & 3.1240 & 0.3734
& 1.9277 & 0.2354 & 1.8335 & 0.2490
& 1.2462 & 0.2254 & 1.1617 & 0.2532 \\
\hline

\textbf{CasCE}\rowstrut
& \textbf{4.0543} & \textbf{0.3839} & \textbf{2.9957} & \textbf{0.3485}
& \textbf{1.8978} & \textbf{0.2279} & \textbf{1.8063} & \textbf{0.2373}
& \textbf{1.2031} & \textbf{0.2204} & \textbf{1.1534} & \textbf{0.2526} \\
\hline
\end{tabular}
}
\caption{Performance comparison on Twitter, Weibo, and APS datasets.}
\label{tab:performance}
\end{table*}

\subsection{Datasets}

We evaluate CasCE on three real-world datasets: Twitter \cite{jing2025casft}, Weibo \cite{cao2017deephawkes}, and APS \cite{shen2014modeling}. Twitter contains hashtag-based tweet cascades collected between March 1 and April 15, 2022. Weibo consists of microblog repost cascades, while APS contains citation cascades from papers published in American Physical Society journals. Following the benchmark settings and transductive protocol used by VNOIP \cite{wang2026vnoip}, the observation windows are set to 1 and 2 days for Twitter, 0.5 and 1 hour for Weibo, and 3 and 5 years for APS. The corresponding prediction times are 15 days, 24 hours, and 20 years. Cascades with fewer than 10 participants within the observation window are removed. The remaining cascades are randomly split into training, validation, and test sets in a 70\%/15\%/15\% ratio. Under this protocol, the global graph is constructed from observation-window relationships across all three splits, without using any prediction-window relationships or labels. Detailed statistics are reported in Table~\ref{tab:dataset_statistics}.

\subsection{Baselines}

We compare CasCE with eight representative information popularity prediction methods. DeepCas \cite{li2017deepcas} represents cascade graphs as sampled diffusion paths and encodes them using a bidirectional recurrent network with attention. DeepHawkes \cite{cao2017deephawkes} integrates the Hawkes process into a neural architecture to capture user influence, self-excitation, and temporal decay. CasCN \cite{chen2019information} employs multidirectional dynamic graph convolutions to model structural and temporal cascade patterns. CasFlow \cite{xu2021casflow} captures hierarchical cascade structures and propagation uncertainty through variational inference and normalizing flows. CTCP \cite{lu2023continuous} constructs dynamic diffusion graphs and continuously updates user and cascade states as events arrive. CasDO \cite{cheng2024probabilistic} combines neural ordinary differential equations with probabilistic diffusion modeling to characterize temporal irregularity and uncertainty. CasFT \cite{jing2025casft} uses neural ODEs to derive dynamic cues that guide future popularity trend generation through a diffusion model. VNOIP \cite{wang2026vnoip} employs bidirectional jump ODEs for cascade sequence modeling and variational neural ODEs for continuous popularity trend generation.

\subsection{Evaluation Metrics}

Following VNOIP \cite{wang2026vnoip}, we report mean squared logarithmic error (MSLE) and the log-space mean absolute percentage error, denoted as MAPE for consistency:
\begin{equation}
\begin{aligned}
    \mathrm{MSLE}
    &=
    \frac{1}{B}
    \sum_{b=1}^{B}
    \left(
        \log_{2}(\Delta P_b+1)
        -
        \log_{2}(\widehat{\Delta P}_b+1)
    \right)^2, \\
    \mathrm{MAPE}
    &=
    \frac{1}{B}
    \sum_{b=1}^{B}
    \left|
        \frac{
            \log_{2}(\Delta P_b+2)
            -
            \log_{2}(\widehat{\Delta P}_b+2)
        }{
            \log_{2}(\Delta P_b+2)
        }
    \right|,
\end{aligned}
\label{eq:evaluation_metrics}
\end{equation}
where $\Delta P_b$ and $\widehat{\Delta P}_b$ are the ground-truth and predicted incremental popularity of the $b$-th cascade, respectively, and $B$ is the number of test cascades. Lower values are better.

\subsection{Implementation Details}

The batch size is set to 64, and key hyperparameters are selected on the validation set. All methods use validation-based early stopping with a patience of 10 epochs. The local and global structural representations both have a dimension of 40. The community state dimension is set to 80, except for Weibo with the 0.5-hour observation window, where it is set to 96. The latent and hidden dimensions of the Koopman module are 64 and 128, respectively. GELU is mainly used in the encoding and dynamics modules, while ReLU and Softplus are used in the prediction heads. We optimize the model using AdamW with a weight decay of $1 \times 10^{-4}$. The learning rate is set to $1 \times 10^{-3}$ for Twitter and $5 \times 10^{-4}$ for Weibo and APS. The community evolution solver is set to \texttt{dopri5}, except on Weibo, where \texttt{rk4} is used.

\subsection{Performance Comparison}

Table~\ref{tab:performance} compares CasCE with the baselines on the three datasets. CasCE achieves the lowest MSLE and MAPE across all six observation settings. Relative to the strongest baseline in each setting, CasCE reduces MSLE by 2.5\%--13.4\% and MAPE by 0.4\%--10.0\%. On Twitter, CasCE reduces MSLE and MAPE by 3.2\% and 1.3\% under the 1-day setting and by 8.5\% and 3.8\% under the 2-day setting, respectively. Larger improvements are observed on Weibo, where CasCE reduces the two metrics by 12.0\% and 7.4\% under the 0.5-hour setting and by 13.4\% and 10.0\% under the 1-hour setting. These results suggest that event-controlled community evolution is particularly useful for diffusion processes unfolding over short time scales, where different communities may exhibit distinct growth patterns. On APS, CasCE also consistently outperforms the baselines under both observation settings, despite the smaller margins, showing its effectiveness in modeling long-term citation dynamics.

\subsection{Ablation Study}

We evaluate four CasCE variants: \textbf{w/o CM} treats the observed cascade as a single diffusion unit; \textbf{w/o CE} removes event-controlled community evolution; \textbf{w/o HCA} replaces hierarchical aggregation with direct aggregation; and \textbf{w/o CDF} removes cross-window dynamics forecasting. With all other settings fixed, every variant underperforms CasCE across all datasets, observation settings, and metrics (Table~\ref{tab:performance}). The largest degradation comes from w/o CM, which increases MSLE and MAPE by 6.1\% and 5.8\% on average, highlighting the importance of modeling heterogeneous community diffusion. The drops from w/o CE and w/o HCA confirm the benefits of evolving community states and hierarchically aggregating their time-varying effects. Despite its smaller average impact, w/o CDF degrades performance, demonstrating the value of cross-window forecasting.

\begin{figure}[t]
    \centering
    \includegraphics[width=\columnwidth]{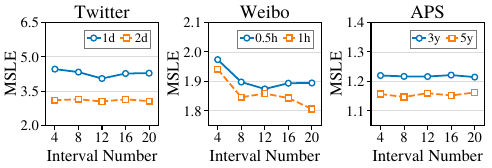}
    \caption{Impact of the number of observation intervals.}
    \label{fig:sensitivity_intervals}
    \centering
    \includegraphics[width=\columnwidth]{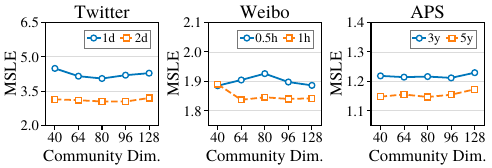}
    \caption{Impact of the community state dimension.}
    \label{fig:sensitivity_dimension}
\end{figure}

\begin{table}[t]
    \centering
    \includegraphics[width=\columnwidth]{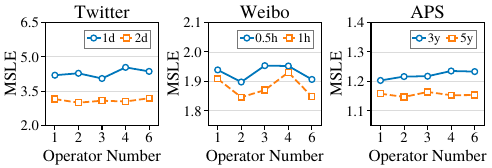}
    \captionof{figure}{Impact of the number of Koopman operators.}
    \label{fig:sensitivity_operators}

    \centering
    \setlength{\tabcolsep}{3pt}

    \resizebox{\columnwidth}{!}{%
        \begin{tabular}{c|cc|cc|cc}
            \hline
            \multirow{2}{*}{%
                \shortstack{\textbf{Partition}\\\textbf{Method}}}
            & \multicolumn{2}{c|}{\rowstrut Twitter (1 day)}
            & \multicolumn{2}{c|}{Weibo (0.5 hour)}
            & \multicolumn{2}{c}{APS (3 years)} \\
            \cline{2-7}
            \rowstrut
            & MSLE & MAPE
            & MSLE & MAPE
            & MSLE & MAPE \\
            \hline

            \rowstrut Infomap
            & 4.1008 & 0.4035 & 1.9096 & 0.2334 & 1.2232 & 0.2255 \\
            \rowstrut LPA 
            & 4.3589 & 0.3848 & 1.9027 & 0.2348 & 1.2245 & 0.2216 \\
            \rowstrut Walktrap 
            & 4.2727 & 0.3981 & 1.9961 & 0.2463 & 1.2289 & 0.2268 \\
            \rowstrut Leiden 
            & 4.2385 & 0.4004 & 1.9068 & 0.2290 & 1.2177 & 0.2227 \\
            \rowstrut GM 
            & 4.0971 & \textbf{0.3804} & 1.9402 & 0.2358 & 1.2187 & \textbf{0.2171} \\
            \rowstrut Louvain 
            & \textbf{4.0543} & 0.3839 & \textbf{1.8978} & \textbf{0.2279} & \textbf{1.2031} & 0.2204 \\
            \hline
        \end{tabular}%
    }
    \captionof{table}{Performance comparison of different community detection algorithms.}
    \label{tab:community_partition}
\end{table}

\subsection{Parameter Sensitivity}

We examine three key hyperparameters: the number of observation intervals $L$, the community state dimension $d_c$, and the number of Koopman operators $J$. Each hyperparameter is varied while the remaining settings are kept fixed. As shown in Figs.~\ref{fig:sensitivity_intervals}--\ref{fig:sensitivity_operators}, CasCE remains relatively stable across different configurations. For the interval number, $L=12$ generally yields favorable or near-optimal performance. Further increasing $L$ does not consistently reduce prediction errors, indicating that overly fine temporal partitioning may produce sparse community growth signals across consecutive time intervals. Performance generally improves as $d_c$ increases to 80, whereas larger community state dimensions provide no consistent benefit. For the operator number, a small operator bank is sufficient to capture heterogeneous future dynamics, with $J=2$ performing competitively in most settings.

\subsection{Effect of Community Partition}

With all other model components and training settings fixed, we compare six partitioning algorithms: Infomap \cite{rosvall2008maps}, the Label Propagation Algorithm \cite{raghavan2007near}, Walktrap \cite{pons2006computing}, Leiden \cite{traag2019louvain}, Greedy Modularity \cite{clauset2004finding}, and Louvain \cite{blondel2008fast}. As shown in Table~\ref{tab:community_partition}, performance varies moderately across these algorithms. Greedy Modularity yields the lowest MAPE on Twitter and APS, while Louvain yields the lowest MSLE on all three datasets and the lowest MAPE on Weibo. Infomap, the Label Propagation Algorithm, and Leiden are also competitive, whereas Walktrap exhibits larger errors, particularly on Weibo. Given its competitive performance and computational efficiency, we adopt Louvain as the default partitioning method.

\section{Conclusion}

In this work, we propose CasCE, an event-controlled community evolution framework for information popularity prediction. CasCE hierarchically aggregates event-driven community states and forecasts future growth trajectories. These forecasts are combined with observed cascade representations to predict popularity increments. Experiments on three real-world datasets demonstrate that CasCE outperforms state-of-the-art methods, achieving performance improvements of up to 13.4\% over the strongest baselines. Future work will explore adaptive community partitioning to capture evolving community structures.



\bibliography{aaai2027}


\end{document}